\documentclass[aps,prd,twocolumn,10pt,floatfix,nofootinbib,superscriptaddress]{revtex4-2}
\usepackage{amsmath,amssymb,mathtools,bm,graphicx,booktabs,hyperref,microtype}
\usepackage{orcidlink}
\usepackage{xcolor,etoolbox}
\hypersetup{colorlinks=true,allcolors=black}

\begin{document}
\title{Critical relaxation and the source history of inflationary tracking}
\author{Francisco Tello-Ortiz \orcidlink{0000-0002-7104-5746}}
\email{francisco.tello@ufrontera.cl}
\affiliation{Departamento de Ciencias F\'isicas, Universidad de La Frontera, Casilla 54-D, 4811186 Temuco, Chile}

\author{A. V\'asquez\orcidlink{0009-0009-4925-5630}}
\email{avasquez03@ucn.cl}
\affiliation{Unidad de Equipamiento Cient\'ifico (Maini), Universidad Cat\'olica del Norte, Av. Angamos 0610, Antofagasta, Chile}

\author{Ali \"Ovg\"un\orcidlink{0000-0002-9889-342X}}
\email{ali.ovgun@emu.edu.tr}
\affiliation{Physics Department, Faculty of Arts and Sciences, Eastern Mediterranean University,
Famagusta, 99628 North Cyprus via Mersin 10, T\"urkiye}

\begin{abstract}
We reconstruct the source $J$ that drives a relaxing condensate along an inflationary trajectory with $\dot\phi^2=\gamma H^{-m}$. The canonical scalar is proportional to the condensate mean, which obeys a linear relaxation equation. For $m>0$ and $\tau\propto H^{-\ell}$ with $\ell\geq0$, the instantaneous equilibrium mean $\chi J$ contains two terms of opposite sign in addition to an arbitrary offset. The accumulated field excursion scales as $H^{1+m/2}$ and the lag as $H^{-\ell-m/2}$. If $\chi$ is a power of $H$, a single power of $H$ in $J$ cannot sustain exact tracking. Four logarithmically spaced samples of $\chi J$ determine $m$ for known $\ell$. The same recurrence then predicts a fifth sample. For constant mobility $\Gamma=\chi/\tau$, $m=6$ and $\ell=2$, the sharp minimum of $\Gamma\Delta J/|\dot\mu_{\rm end}|$ over the final 55 e-folds is $0.20093$, where $\Delta J$ is the peak-to-peak variation and $\mu$ the mean. We separate mean motion from fluctuations using finite-time increments and the quantum Fisher information of a displaced thermal oscillator. At the same cosmological benchmark, numerical mode evolution gives $n_s=0.97750$ and $r=0.03580$.
\end{abstract}

\maketitle

\section{Introduction}\label{sec:intro}
A scalar field can drive inflation and generate primordial perturbations \cite{Guth1981,Linde1982,AlbrechtSteinhardt1982,Starobinsky1980,MukhanovChibisov1981}. If that field represents the mean of a collective coordinate near a phase transition, its static susceptibility measures how strongly the mean responds to a change in the source. What determines how fast the mean moves?

Oikonomou \cite{Oikonomou2026} proposed a microscopic origin for the tracking law
\begin{equation}\label{eq:tracking}
\dot\phi^2=\gamma H^{-m},\qquad \gamma>0,
\end{equation}
which admits analytic solutions for a canonical scalar \cite{Oikonomou2026b} and for a power-law kinetic term in $k$-essence \cite{OikonomouKessence2026}. In the proposed microscopic picture, $\dot\phi^2$ measures a squared speed in the space of states. Taking that speed squared to scale as the static susceptibility $\chi\propto\xi^{2-\eta}$, with correlation length $\xi\propto H^{-z_H}$, gives $m=z_H(2-\eta)$. The same proposal discusses the inverse power $\chi^{-1}$ suggested by Landau--Khalatnikov relaxation. The two estimates refer to different assumptions about the dynamics.

We examine the proposed scaling using the Bures metric. For a ground state parametrized by an external source, the quantum Fisher information (QFI) and the static susceptibility probe different inverse moments of the excitation spectrum. A single oscillator illustrates the difference. As its frequency falls, the ground-state QFI grows as $2\chi^{3/2}$. At any fixed nonzero temperature it eventually grows as $\beta\chi$, where $\beta$ is the inverse temperature.

The time dependence of the source then matters. A fluctuating coordinate can move between measurements even when its mean is at rest. In Secs.~\ref{sec:kinetics} and \ref{sec:projection} we separate the two contributions using the measurement interval and the fraction of the squared Bures speed carried by a change in the mean.

We then reconstruct the source needed to sustain a given canonical tracking trajectory. The exact background in Sec.~\ref{sec:cosmo} fixes the accumulated field excursion, while the mean equation in Sec.~\ref{sec:source} fixes the instantaneous lag. Together they determine the shape of the source and a lower bound on its variation. We compare the canonical predictions with published joint contours in the $(n_s,r)$ plane \cite{Calabrese2025,Balkenhol2025} and integrate the scalar and tensor modes at a representative pivot.

We work in units $\hbar=c=k_B=1$ and use the reduced Planck mass $M_{\rm Pl}=(8\pi G)^{-1/2}$. We distinguish the exponent $z_Q$ of the ground-state gap from the relaxation exponent $z_d$ of the stochastic mode. The exponent $z_H$ relates the correlation length to $H$.

\section{Static response versus quantum information geometry}\label{sec:qfi}
\subsection{Two spectral moments}
Consider a Hamiltonian $\mathcal H(J)=\mathcal H_0-J\mathcal O$ with a nondegenerate ground state $|0(J)\rangle$. The static susceptibility is $\chi=\partial_J\langle\mathcal O\rangle_J|_{J=0}=-\partial_J^2E_0$. For a uniform source coupled to an extensive order parameter $\mathcal O=\int\mathrm{d}^dx\,o(\mathbf x)$ in a translation-invariant volume $\mathcal V$, define the connected ground-state correlator $C(\mathbf x,\tau_E)=\langle o(\mathbf x,\tau_E)o(\mathbf 0,0)\rangle_c$ at positive imaginary time. The susceptibility density and its singular part obey

\begin{equation}\label{eq:chi_scaling}
\begin{aligned}
 \frac{\chi}{\mathcal V}&=2\int_0^\infty\mathrm{d}\tau_E
        \int\mathrm{d}^dx\, C(\mathbf x,\tau_E),\\
 \left(\frac{\chi}{\mathcal V}\right)_{\rm sing}
   &\sim\xi^{d+z_Q-2\Delta_o}=\xi^{2-\eta}.
\end{aligned}
\end{equation}

The second line assumes critical scaling of the order parameter with dimension $2\Delta_o=d+z_Q-2+\eta$ \cite{Fisher1967,Wilson1971,WilsonFisher1972,VenutiZanardi2007}. In the spectral representation we use the extensive susceptibility and QFI, whose densities are $\chi/\mathcal V$ and $\mathcal F_Q/\mathcal V$.
For a family of states $\rho_\lambda$, the QFI \cite{Helstrom1969,BraunsteinCaves1994,Petz1996,Paris2009} is $\mathcal{F}_Q(\lambda)=\mathrm{Tr}(\rho_\lambda L_\lambda^2)$, with the symmetric logarithmic derivative defined by $\partial_\lambda\rho_\lambda=(\rho_\lambda L_\lambda+L_\lambda\rho_\lambda)/2$. For pure states it reduces to $\mathcal{F}_Q=4\big(\langle\partial_\lambda\psi|\partial_\lambda\psi\rangle-|\langle\psi|\partial_\lambda\psi\rangle|^2\big)$, and it defines the Bures line element $\mathrm{d}s_B^2=\mathcal{F}_Q\,\mathrm{d}\lambda^2/4$.

First-order perturbation theory gives $|\partial_J0\rangle_\perp=\sum_{n>0}|n\rangle\langle n|\mathcal O|0\rangle/(E_n-E_0)$. Introducing the positive spectral weight
\begin{equation}
\mathcal S_{\mathcal O}(\Omega)=\sum_{n>0}|\langle n|\mathcal O|0\rangle|^2\delta(\Omega-E_n+E_0),\qquad \Omega>0,
\end{equation}
both quantities follow as moments of the same distribution,
\begin{equation}\label{eq:moments}
\chi=2\int_0^\infty\frac{\mathcal S_{\mathcal O}(\Omega)}\Omega\,\mathrm{d}\Omega,\qquad
\mathcal{F}_Q=4\int_0^\infty\frac{\mathcal S_{\mathcal O}(\Omega)}{\Omega^2}\,\mathrm{d}\Omega.
\end{equation}
The QFI carries one additional inverse power of the excitation energy. For a phase generated by $\mathcal O$, the parameter encoded in the state changes and the relation to the dynamical susceptibility involves a different spectral weight \cite{Hauke2016,FrerotRoscilde2016}.

If the spectral weight is supported on $\Delta_g\leq\Omega\leq\Lambda$, the pointwise inequalities $\Lambda^{-1}\mathcal S_{\mathcal O}/\Omega\leq\mathcal S_{\mathcal O}/\Omega^2\leq\Delta_g^{-1}\mathcal S_{\mathcal O}/\Omega$ integrate to the exact bounds
\begin{equation}\label{eq:bounds}
\frac{2\chi}{\Lambda}\leq\mathcal{F}_Q\leq\frac{2\chi}{\Delta_g}.
\end{equation}
Proportionality, $\mathcal{F}_Q\simeq2\chi/\Omega_0$, holds when the weight is concentrated at a single gapped frequency $\Omega_0$. At criticality the gap closes and the upper bound loses control. Consider the regulated weight $\mathcal S_{\mathcal O}=B\,\Omega^s f(\Omega/\Lambda)$ above $\Delta_g$, with fixed $B$, a regular $f(0)>0$ and a fixed ultraviolet cutoff. For $0<s<1$ the susceptibility is infrared finite while $\mathcal{F}_Q\sim\Delta_g^{s-1}$ diverges. For $-1<s<0$ both diverge, as $\chi\sim\Delta_g^{s}$ and $\mathcal{F}_Q\sim\Delta_g^{s-1}$. At $s=0$ the susceptibility is logarithmic while $\mathcal{F}_Q\sim\Delta_g^{-1}$, and at $s=1$ the QFI is logarithmic while $\chi$ is finite.

For a finite system of size $L$, the ratio $\mathcal F_Q/\chi$ is twice the mean of $1/\Omega$ with weight $\mathcal S_{\mathcal O}(\Omega)/\Omega$. If both moments are dominated by the same critical scale $\Delta_g\sim L^{-z_Q}$ with finite scaled moments, this ratio scales as $L^{z_Q}$ \cite{ZanardiPaunkovic2006,VenutiZanardi2007,ZanardiParisVenuti2008,Gu2010}. For a spectrum whose static response is dominated by high frequencies, Eq.~\eqref{eq:bounds} allows a weaker divergence. In particular, $\mathcal S_{\mathcal O}=B\sqrt{\Omega}$ on $[\Delta_g,\Lambda]$ gives $\mathcal F_Q/\chi=2/\sqrt{\Lambda\Delta_g}$, which grows as $L^{z_Q/2}$ at fixed $\Lambda$.

The geometric speed along a trajectory $\lambda(t)$ is $\mathcal V_B^2=\mathcal{F}_Q\dot\lambda^2/4$. The product is invariant under a change of coordinate on the path. Traversing that path twice as fast at the same state multiplies $\mathcal V_B^2$ by four.

\begin{figure}[t]
\centering\includegraphics[width=\columnwidth]{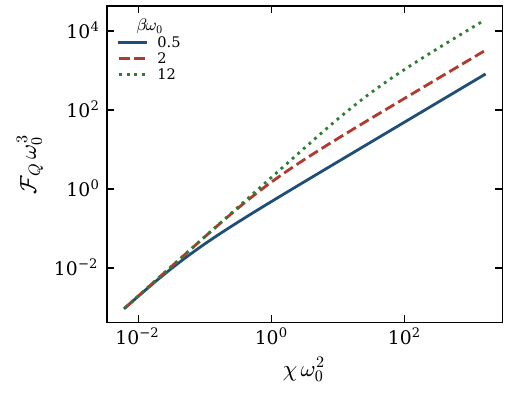}
\caption{Source QFI of a thermal oscillator. Each curve varies $\omega$ at fixed $\beta$ with $\chi=\omega^{-2}$. For a reference frequency $\omega_0$, the solid, dashed and dotted curves have $\beta\omega_0=0.5$, 2 and 12, respectively. Their logarithmic slopes fall from $3/2$ to 1 as $\beta\omega$ decreases. The coldest oscillator crosses over at the largest susceptibility.}\label{fig:qfi}
\end{figure}

\subsection{Exact Gaussian mode and thermal crossover}
The displaced oscillator
\begin{equation}\label{eq:osc}
\mathcal H_J=\frac{p^2}{2}+\frac{\omega^2}{2}\left(q-\frac{J}{\omega^2}\right)^2-\frac{J^2}{2\omega^2}
\end{equation}
realizes Eq.~\eqref{eq:moments} with a single line at $\Omega=\omega$. Its ground state is a translated Gaussian with $\langle q\rangle_J=J/\omega^2$, so that
\begin{equation}\label{eq:oscqfi}
\chi=\frac{1}{\omega^2},\qquad
\mathcal{F}_Q=\frac{4}{\omega^2}\langle(q-\langle q\rangle)^2\rangle=\frac{2}{\omega^3}=2\chi^{3/2}.
\end{equation}
The overlap $|\langle\psi_J|\psi_{J+\delta J}\rangle|^2=\exp[-(\delta J)^2/(2\omega^3)]$ gives the same result independently of phase conventions. In the soft-mode limit the QFI therefore grows faster than the susceptibility.

At inverse temperature $\beta$, the displaced thermal state is Gaussian with mean $J/\omega^2$ and variance $\sigma_q^2=\coth(\beta\omega/2)/(2\omega)$. For a displacement family the QFI coincides with the optimal homodyne Fisher information,
\begin{equation}\label{eq:thermalqfi}
\mathcal{F}_Q^{(\beta)}=\frac{(\partial_J\langle q\rangle)^2}{\sigma_q^2}=\frac{2}{\omega^3}\tanh\!\left(\frac{\beta\omega}{2}\right),
\end{equation}
while $\chi=\omega^{-2}$ is temperature independent. In the classical regime $\beta\omega\ll1$ one finds $\mathcal{F}_Q^{(\beta)}\simeq\beta\chi$. In Fig.~\ref{fig:qfi}, the curves separate as $\beta\omega$ falls through order unity. The crossover occurs at $\chi\omega_0^2\sim(\beta\omega_0)^2$. A linear dependence on $\chi$ also occurs in the ground state if the spectral weight changes at fixed frequency $\Omega_0$. Equation~\eqref{eq:moments} then gives $\mathcal F_Q/\chi=2/\Omega_0$. Converting the source QFI into a squared Bures speed along a path with fixed $\omega$ and $\beta$ introduces the factor $\dot J^2/4$.

\section{Critical kinetics and the kinetic exponent}\label{sec:kinetics}
\subsection{Relaxational collective mode}
To follow a collective coordinate with a finite relaxation time $\tau$, we take $X$ to obey
\begin{equation}\label{eq:OU}
\dot X=-\frac{X-\chi J}{\tau}+\zeta(t),\qquad
\langle\zeta(t)\zeta(t')\rangle=\frac{2T_*\chi}{\tau}\delta(t-t'),
\end{equation}
which for fixed coefficients and zero-mean Gaussian white noise is the Ornstein--Uhlenbeck process \cite{Gardiner2004,Risken1996,BreuerPetruccione2002} with stationary variance $T_*\chi$. For $Y=X-\chi J$ at constant source,
\begin{equation}\label{eq:OUcorr}
\langle Y(t+s)Y(t)\rangle=T_*\chi e^{-|s|/\tau},\qquad
\chi_R(\Omega)=\frac{\chi}{1-i\Omega\tau}.
\end{equation}
At zero frequency the response measures $\chi=\partial_J\langle X\rangle_{\rm eq}$, while its frequency width measures $1/\tau$. We normalize $X$ independently of $\xi$ and assume its response has the static exponent $2-\eta$ in Eq.~\eqref{eq:chi_scaling}. Its time scale follows from the kinetics.

In the Landau--Khalatnikov form of the same dynamics, $\dot X=-\Gamma\,\partial F/\partial X+\zeta$ with $F=(X-\chi J)^2/(2\chi)$ and a regular kinetic coefficient $\Gamma$, the relaxation time is
\begin{equation}\label{eq:vanhove}
\tau=\frac{\chi}{\Gamma}\sim\xi^{2-\eta}.
\end{equation}
This is the conventional van Hove theory of critical slowing down, $z_d=2-\eta$ \cite{VanHove1954,HohenbergHalperin1977}. In interacting model A the order-parameter correlator has a dynamical scaling function and the leading dynamical correction is $z_d=2+c\,\eta+\cdots$ \cite{HohenbergHalperin1977}.

\subsection{Finite-resolution velocity}
\begin{figure}[t]
\centering\includegraphics[width=\columnwidth]{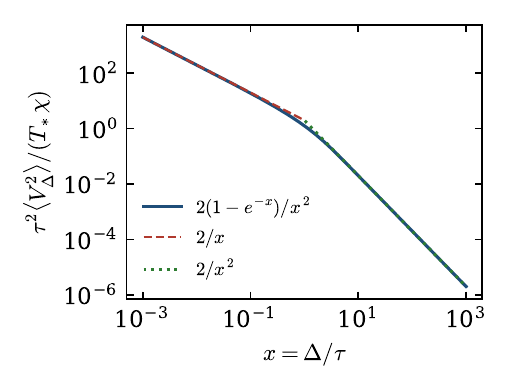}
\caption{Stationary fluctuation variance in units of $T_*\chi/\tau^2$. The solid curve is $2(1-e^{-x})/x^2$ with $x=\Delta/\tau$. The dashed $2/x$ and dotted $2/x^2$ lines give the short- and long-interval limits. Increasing $\tau$ at fixed $\Delta$ moves the measurement to the left. Setting $\Delta=c\tau$ keeps it at $x=c$.}\label{fig:resolution}
\end{figure}

With white noise the mean-square derivative diverges. Two measurements separated by a finite interval $\Delta$ give $V_\Delta(t)=[X(t+\Delta)-X(t)]/\Delta$. For a stationary mode at constant source, Eq.~\eqref{eq:OUcorr} gives
\begin{equation}\label{eq:finiteV}
\langle V_\Delta^2\rangle=\frac{2T_*\chi}{\Delta^2}\left(1-e^{-\Delta/\tau}\right).
\end{equation}
It behaves as $2T_*\chi/(\tau\Delta)$ for $\Delta\ll\tau$ and as $2T_*\chi/\Delta^2$ for $\Delta\gg\tau$ (Fig.~\ref{fig:resolution}).

Let the critical inputs scale as
\begin{equation}\label{eq:critical_laws}
\chi\sim\xi^{2-\eta},\quad \tau\sim\xi^{z_d},\quad T_*\sim\xi^{\vartheta},\quad \xi=\xi_0\left(\frac{H}{M_0}\right)^{-z_H},
\end{equation}
where $\xi_0$ and $M_0$ are fixed reference scales. We compare stationary ensembles at different $\xi$ and constant source. A sampling interval proportional to the relaxation time, $\Delta=c\,\tau$, gives $\langle V_{c\tau}^2\rangle=2(1-e^{-c})c^{-2}T_*\chi/\tau^2\sim H^{-m_{\rm dyn}}$, while a fixed resolution with $\tau\to\infty$ gives $\langle V_\Delta^2\rangle\sim T_*\chi/\tau\sim H^{-m_{\rm fixed}}$, with
\begin{align}
m_{\rm dyn}&=z_H(2-\eta+\vartheta-2z_d),\label{eq:mdyn}\\
m_{\rm fixed}&=z_H(2-\eta+\vartheta-z_d).\label{eq:mfixed}
\end{align}
The fluctuation exponents in Eqs.~\eqref{eq:mdyn} and \eqref{eq:mfixed} coincide with the proposed static value $z_H(2-\eta)$ for $\vartheta=2z_d$ and $\vartheta=z_d$, respectively. The corresponding noise temperatures grow as $\tau^2$ and $\tau$.

For the relaxational dynamics of Eq.~\eqref{eq:vanhove} at constant noise temperature, $\vartheta=0$, the exponents become
\begin{equation}\label{eq:modelA}
m_{\rm dyn}=-z_H(2-\eta),\qquad m_{\rm fixed}=0.
\end{equation}
For stationary fluctuations about the mean, the resolution $\Delta=c\tau$ gives $\langle V_{c\tau}^2\rangle\propto\chi^{-1}$, the same power as the Landau--Khalatnikov estimate discussed in Ref.~\cite{Oikonomou2026}. At fixed $\Delta$ the leading variance tends to $2T_*\Gamma/\Delta$. Keeping the leading correction $z_d\simeq2+c\eta$ in Eq.~\eqref{eq:mfixed} at $\vartheta=0$ instead gives $m_{\rm fixed}\simeq-z_H(1+c)\eta$ if the single-exponential correlation is retained. More generally the short-time behavior of the scaling function enters the fixed-resolution limit.

\subsection{Condensate motion versus fluctuations}
To relate the collective coordinate to a homogeneous classical inflaton, consider the motion of its mean $\mu=\langle X\rangle$. At constant $\chi$ and $\tau$ and with a time-dependent source, $\tau\dot\mu+\mu=\chi J(t)$ has the retarded solution
\begin{equation}\label{eq:convolution}
\mu(t)=\frac{\chi}{\tau}\int_{-\infty}^t e^{-(t-s)/\tau}J(s)\,\mathrm{d}s.
\end{equation}
For harmonic driving $J=\Re[J_0e^{-i\Omega t}]$ the cycle-averaged condensate kinetic term is
\begin{equation}\label{eq:meanv}
\overline{\dot\mu^2}=\frac{\Omega^2\chi^2|J_0|^2}{2(1+\Omega^2\tau^2)},
\end{equation}
which scales as $\chi^2$ in the slow-drive regime and as $\chi^2/\tau^2$ in the fast-drive regime at fixed $\Omega$ and $J_0$. The fluctuation variance in Eq.~\eqref{eq:finiteV} is linear in $\chi$ at fixed $T_*,\tau,\Delta$. For a source varying on a time scale much longer than $\tau$, Eq.~\eqref{eq:convolution} yields the adiabatic series $\mu=\chi(J-\tau\dot J+\tau^2\ddot J+\cdots)$, so $\dot\mu=\chi\dot J-\chi\tau\ddot J+\cdots$. A constant source leaves the relaxed mean stationary when $\chi$ is fixed. When $\chi$ and $\tau$ evolve, the first iterate is $\mu\simeq\chi J-\tau\,\mathrm{d}(\chi J)/\mathrm{d}t$, provided the coefficients and source vary smoothly on timescales long compared with $\tau$. Even a constant source can then drive the mean through $\dot\mu\simeq J\dot\chi$.

The breakdown of this expansion depends on the history of the control parameter. For a linear quench $g=t/t_Q$ with $\tau=\tau_0|g|^{-\nu z_d}$, where $\nu$ is the correlation-length exponent, the Kibble--Zurek estimate equates $\tau$ to $|g/\dot g|$ and gives $|\hat t|=(\tau_0 t_Q^{\nu z_d})^{1/(1+\nu z_d)}$ \cite{Kibble1976,Zurek1985,Zurek1996,Damski2005,Polkovnikov2005,DeGrandiPolkovnikov2010}. For a cosmological quench $g=g(H)$, the same freeze-out condition reads $\tau(g)=|g/[g_{,H}\dot H]|$ along the background.

The two velocities enter different terms of the measured increment. Writing $X=\mu+\delta X$ with $\langle\delta X\rangle=0$,
\begin{equation}\label{eq:decomp}
\langle V_\Delta^2\rangle=\left[\frac{\mu(t+\Delta)-\mu(t)}{\Delta}\right]^2+\frac{\langle[\delta X(t+\Delta)-\delta X(t)]^2\rangle}{\Delta^2}.
\end{equation}
With a constant field map $\phi=\mathcal A\mu$, the first term tends to $\dot\mu^2$ as $\Delta\to0$, and the homogeneous kinetic energy is $\mathcal A^2\dot\mu^2/2$. For the second term, Eqs.~\eqref{eq:mdyn}--\eqref{eq:modelA} describe stationary ensembles. When the coefficients vary in time, the variance $C_X(t)=\langle\delta X^2(t)\rangle$ retains a memory of the earlier evolution. For deterministic coefficients in Eq.~\eqref{eq:OU}, the propagator $G=\exp[-\int_t^{t+\Delta}\mathrm ds/\tau(s)]$ gives
\begin{align*}
 \dot C_X &=2(T_*\chi-C_X)/\tau ,\\
 \langle[\delta X(t+\Delta)-\delta X(t)]^2\rangle
 &= C_X(t+\Delta)+(1-2G)C_X(t).
\end{align*}
The cross term follows from $\langle\delta X(t+\Delta)\delta X(t)\rangle=G C_X(t)$. In equilibrium, $C_X=T_*\chi$ and $G=e^{-\Delta/\tau}$ recover Eq.~\eqref{eq:finiteV}. If fluctuations gravitate, their stress tensor can affect the background and their noise correlations can source perturbations \cite{Berera1995,MossXiong2007,Cheung2008,LopezNacirEtAl2012}.

If $\phi=\mathcal A(\xi)\mu$, then $\dot\phi=\mathcal A\dot\mu+\dot{\mathcal A}\mu$. The exponent sum $m=z_H(\alpha+\kappa)$ follows when $\mathcal A^2\sim\xi^\alpha$, $\dot\mu^2\sim\xi^\kappa$ and $|\dot{\mathcal A}\mu|\ll|\mathcal A\dot\mu|$. It also follows if the effective action supplies a canonical field differential $\mathrm d\phi=\sqrt Z\,\mathrm d\mu$ with $Z\sim\xi^\alpha$ along the trajectory. In this case $\dot\phi^2=Z\dot\mu^2$ along the path.

\section{Condensate motion in quantum information geometry}\label{sec:projection}
Let the homogeneous field be \(\phi=\mathcal A\mu\), where \(\mathcal A\) is a constant fixed by the collective action and \(\mu(t)=\operatorname{Tr}[\rho(t)X]\) for a time-independent observable \(X\). The trajectory may change the mean of \(X\), its fluctuations, or both. To distinguish these possibilities, define the time symmetric logarithmic derivative \(L_t\) by \(\dot\rho=\{\rho,L_t\}/2\) and put \(\mathcal F_t=\operatorname{Tr}(\rho L_t^2)\). The Bures speed squared along this trajectory is \(\mathcal F_t/4\). Using \(\operatorname{Tr}(\rho L_t)=0\) gives
\begin{align}
 \dot\mu &=\operatorname{Re}\operatorname{Tr}[\rho(X-\mu)L_t],\nonumber\\
 \dot\mu^2 &\leq \operatorname{Var}_\rho(X)\,\mathcal F_t .
 \label{eq:mean_speed_bound}
\end{align}
The second line is the observable speed bound obtained by Cauchy--Schwarz \cite{GarciaPintos2022}. For finite, positive \(\operatorname{Var}_\rho(X)\mathcal F_t\), define the dimensionless projection
\begin{equation}
 \mathcal E_X=\frac{\dot\mu^2}{\operatorname{Var}_\rho(X)\,\mathcal F_t},
 \qquad 0\leq\mathcal E_X\leq1 .
 \label{eq:mean_projection}
\end{equation}
In the symmetric covariance inner product, \(\mathcal E_X\) is the squared cosine of the angle between \(X-\mu\) and \(L_t\). The component parallel to \(X-\mu\) carries the motion of the mean.

As a separate example of a quantum trajectory, take $X=q$ in Eq.~\eqref{eq:osc}, with zero mean momentum and fixed quadrature axes. Specify a path of instantaneous displaced thermal states by their centre \(\mu=J/\omega^2\), frequency \(\omega>0\), and \(v=\beta\omega/2>0\). Their eigenvalues are \(p_n=(1-e^{-2v})e^{-2vn}\). In the instantaneous number basis the spectral formula for \(\mathcal F_t\) reads
\begin{align}
 \mathcal F_t={}&\sum_n\frac{\dot p_n^2}{p_n}
 +2\sum_{n\ne k}\frac{(p_n-p_k)^2}{p_n+p_k}
       |\langle k|\dot n\rangle|^2 .
 \label{eq:trajectory_qfi_spectral}
\end{align}
A translation couples adjacent levels. Changing \(\ln\omega\) at fixed centre couples levels two apart. These matrix elements have disjoint support, while \(\dot v\) contributes through \(\dot p_n\). Evaluating the geometric sums gives the single-mode Gaussian metric along the path \cite{Pinel2013},
\begin{equation}
 \mathcal F_t=
  2\omega\tanh v\,\dot\mu^2+
  \frac{(\dot\omega/\omega)^2}{1+\tanh^2 v}+
  \frac{\dot v^2}{\sinh^2 v}.
 \label{eq:trajectory_gaussian}
\end{equation}
Since \(\operatorname{Var}(q)=(2\omega\tanh v)^{-1}\), the first term divided by \(\mathcal F_t\) is exactly \(\mathcal E_q\). Displacement alone saturates Eq.~\eqref{eq:mean_speed_bound} at every temperature. Along a centred path with \(J=0\) and \(\dot\omega\ne0\), the state has finite speed and the condensate remains at rest. On the ground-state family Eq.~\eqref{eq:trajectory_gaussian} reduces to \(2\omega\dot\mu^2+\dot\omega^2/(2\omega^2)\).

As a numerical check, use oscillator units set by a reference frequency \(\omega_0\), length \(\omega_0^{-1/2}\) and time \(\omega_0^{-1}\). At \((\omega,\mu,v)=(1.3,0.2,0.7)\) with rates \((0.21,-0.17,0.14)\), Eq.~\eqref{eq:trajectory_gaussian} gives \(\mathcal F_t/\omega_0^2=0.09858587\). For a check we diagonalized the oscillator Hamiltonian in a fixed basis of frequency $\omega_0$ and used a central difference of the density matrix with step $2\times10^{-5}/\omega_0$. Bases of 40, 60 and 80 states all reproduce the quoted digits. Displacement accounts for \(46.1\%\) of the squared speed on this trajectory.

Equation~\eqref{eq:mean_projection} identifies $\mathcal E_X\operatorname{Var}_\rho(X)\mathcal F_t$ with $\dot\mu^2$. Given the state trajectory, we can therefore read off the local tracking index wherever $H$ is monotonic and $\dot\mu\ne0$,
\begin{equation}
 m_{\rm eff}(H)=-\frac{d\ln[\mathcal E_X\operatorname{Var}_\rho(X)\mathcal F_t]}
                         {d\ln H}.
 \label{eq:projected_exponent}
\end{equation}
Constancy of this slope tests tracking over the interval. Its value fixes $m$, and one measurement of the projected speed fixes $\gamma=\mathcal A^2\mathcal E_X\operatorname{Var}_\rho(X)\mathcal F_t H^m$.

\section{Canonical tracking cosmology}\label{sec:cosmo}
\subsection{Exact background}
We now impose Eq.~\eqref{eq:tracking} on a minimally coupled canonical scalar in a spatially flat Friedmann--Robertson--Walker (FRW) universe,
\begin{equation}\label{eq:fried}
3M_{\rm Pl}^2H^2=\frac12\dot\phi^2+V(\phi),\qquad
-2M_{\rm Pl}^2\dot H=\dot\phi^2.
\end{equation}
With $A=\gamma/(2M_{\rm Pl}^2)$ the background is $\dot H=-AH^{-m}$, integrated as $H^{m+1}=H_i^{m+1}-(m+1)A(t-t_i)$ for $m\neq-1$. We take the expanding branch $H>0$. For $m=-1$ the solution is $H=H_i\exp[-A(t-t_i)]$. The first Hubble-flow parameter and its flow are
\begin{equation}\label{eq:eps}
\epsilon_H=-\frac{\dot H}{H^2}=AH^{-(m+2)},\qquad
\frac{\mathrm{d}\epsilon_H}{\mathrm{d}N_a}=(m+2)\epsilon_H^2,
\end{equation}
with $N_a=\ln a$. An initially accelerating solution reaches $\epsilon_H=1$ if and only if $m>-2$. At $m=-2$ the solution with $A<1$ inflates at constant $\epsilon_H=A$. For $m<-2$, $\epsilon_H$ falls during expansion and an initially inflating branch continues to accelerate. Counting the e-folds before the end, $N=\ln(a_{\rm end}/a)$, from $\mathrm{d}N_a=-(H^{m+1}/A)\,\mathrm{d}H$ and $H_{\rm end}^{m+2}=A$, one obtains the exact result
\begin{equation}\label{eq:epsN}
\epsilon_H(N)=\frac{1}{1+(m+2)N},\qquad m>-2.
\end{equation}
Integrating $|\mathrm d\phi/\mathrm dN|=M_{\rm Pl}\sqrt{2\epsilon_H}$ over this interval gives the canonical excursion \cite{Lyth1997}
\[
 |\Delta\phi|=\frac{2\sqrt{2}M_{\rm Pl}}{m+2}\left[\sqrt{1+(m+2)N}-1\right].
\]
At fixed $N$ the excursion falls as $(m+2)^{-1/2}$ at large $m$. For example, $N=55$ and $m=1000$ give $|\Delta\phi|=0.660\,M_{\rm Pl}$.

\subsection{Exact potential and its monomial limit}
From $\dot\phi=s\sqrt\gamma H^{-m/2}$, with $s=\mathrm{sign}\,\dot\phi$, one finds $\mathrm{d}\phi/\mathrm{d}H=-s(\sqrt\gamma/A)H^{m/2}$. For $m>-2$ this integrates to $u\equiv H^{(m+2)/2}=B(\phi_0-s\phi)$, with $B=A(m+2)/(2\sqrt\gamma)$. The Friedmann constraint gives $V=M_{\rm Pl}^2H^2(3-\epsilon_H)$ and Eq.~\eqref{eq:eps} gives $\epsilon_H=A/u^2$, so that
\begin{equation}\label{eq:Vmono}
V(\phi)=M_{\rm Pl}^2\,u^{n}\left(3-\frac{A}{u^{2}}\right),\qquad n=\frac{4}{m+2}.
\end{equation}
The leading term is the monomial potential $V\propto(\phi_0-s\phi)^n$. The second term is $-AM_{\rm Pl}^2u^{n-2}$, with magnitude $\epsilon_H/3$ relative to the first. These powers also appear in Eq.~(24) of the preprint version of Ref.~\cite{Oikonomou2026b}. At $m=0$ the exact potential is quadratic with a negative constant. At $m=2$ it is linear with a negative inverse-power correction. In terms of $n$, Eq.~\eqref{eq:epsN} reads $\epsilon_H=n/(n+4N)$, which coincides with the monomial result at leading order.

Homogeneous perturbations of the canonical branch decay at fixed $V(\phi)$. In the Hamilton--Jacobi formulation $\dot\phi=-2M_{\rm Pl}^2H_{,\phi}$ and $V=3M_{\rm Pl}^2H^2-2M_{\rm Pl}^4H_{,\phi}^2$, a homogeneous perturbation at fixed potential and common field value obeys $\mathrm{d}\ln|\delta H|/\mathrm{d}t=-3H$, so $\delta H\propto a^{-3}$ \cite{SalopekBond1990,LiddleParsonsBarrow1994,Kinney2002,EastherKinney2003}.

For $m>0$ a formal continuation past $\epsilon_H=1$ reaches $H=0$ in finite time. Integration of $H\,\mathrm{d}t$ down to $H=0$ gives $1/(m+2)$ further e-folds, or $0.125$ at $m=6$. In this limit $\dot H\to-\infty$, $V\to-\infty$ and the pressure diverges \cite{Oikonomou2026b}. A reheating phase would require a departure from this trajectory before the singularity. We therefore treat the number of e-folds $N_*$ from pivot exit to the end of inflation as an input. In a pivot-matching calculation with fixed inflationary energy scales and mean reheating equation of state $w_{\rm re}$, a reheating duration $N_{\rm re}$ shifts $N_*$ relative to instantaneous reheating by $-(1-3w_{\rm re})N_{\rm re}/4$, up to thermal degrees-of-freedom factors \cite{Dai2014,MartinRingevalVennin2014,Baumann2009}. For matter-like reheating, four additional e-folds of reheating lower $N_*$ by one.

\subsection{Normalization}
The scalar amplitude $A_s\simeq H_*^2/(8\pi^2M_{\rm Pl}^2\epsilon_{H*})$ and $r_*\simeq16\epsilon_{H*}$ give $H_*^2/M_{\rm Pl}^2\simeq\pi^2A_sr_*/2$, so a tensor measurement fixes the inflationary scale independently of $m$ at leading slow-roll order. The tracking amplitude follows as
\begin{equation}\label{eq:gammafromAs}
\gamma=2M_{\rm Pl}^2\,\epsilon_{H*}H_*^{m+2},\qquad [\gamma]=\mathrm{mass}^{4+m}.
\end{equation}
With the exponent fixed, the pivot values $(H_*,\epsilon_{H*})$ therefore determine the normalization to compare with $\mathcal A^2\dot\mu_*^2H_*^m$ for the collective coordinate of Sec.~\ref{sec:kinetics}.

\section{The source required for exact tracking}\label{sec:source}

\subsection{Reconstructing the source history}
We take $m>0$ and identify $\phi=\mathcal A\mu$ with constant $\mathcal A\ne0$. Given a trajectory, the linear mean equation $\tau\dot\mu+\mu=\chi J$ determines the source that would produce it. The same inverse problem arises when one reconstructs the centre of an overdamped harmonic trap from the motion of the trapped particle \cite{SchmiedlSeifert2007}. Here the instantaneous equilibrium mean is $\chi J$, and the scalar background supplies the time dependence of $H$.

This construction uses the relaxation law as a constitutive relation for the prescribed mean. Equation~\eqref{eq:fried} already implies $\dot\rho_\phi+3H\dot\phi^2=0$, with $\rho_\phi=\dot\phi^2/2+V$. If a dynamical source exchanges energy with the scalar, its stress tensor and the transfer term must enter a coupled solution for the background.

Choose a reference $H_0>0$ and write $h=H/H_0$, $\epsilon_0=\epsilon_H(H_0)$. Assume that the instantaneous susceptibility and relaxation time follow
\begin{equation}
 \chi=\chi_0 h^{-p},\qquad \tau=\tau_0 h^{-\ell},
 \qquad p>0,\quad \ell\geq 0 ,
 \label{eq:source_scaling}
\end{equation}
with $\chi_0,\tau_0>0$. For the critical scalings of Sec.~\ref{sec:kinetics}, $p=z_H(2-\eta)$ and $\ell=z_H z_d$. Put $v_0=\dot\mu(H_0)$, so $\mathcal A^2v_0^2=\gamma H_0^{-m}$, and define $b=1+m/2$, $d=\ell+m/2$. Tracking fixes $\dot\mu=v_0h^{-m/2}$, while the background gives $\dot h=-\epsilon_0H_0 h^{-m}$. Dividing these rates and integrating fixes the mean up to an integration constant $\mu_c$. Substitution in the mean equation gives the required source,
\begin{align}
 \mu(h)&=\mu_c-\frac{v_0}{b\epsilon_0 H_0}h^b,\nonumber\\
 S(h)\equiv\chi(h)J(h)
 &=\mu_c-\frac{v_0}{b\epsilon_0 H_0}h^b
       +\tau_0v_0 h^{-d}. \label{eq:inverse_source}
\end{align}
The growing power in $S$ accumulates the field excursion. The decaying power is the instantaneous displacement $\tau\dot\mu$ required to sustain the velocity against relaxation. Conversely, prescribing $J=S/\chi$ from Eq.~\eqref{eq:inverse_source} and initializing the mean on the first line gives this trajectory by uniqueness of the linear mean equation.

The source $J$ necessarily contains the two powers $h^{p+b}$ and $h^{p-d}$. Their coefficients are nonzero and their exponents are distinct from each other and from the optional offset power $h^p$. Linear independence of powers on an open interval therefore excludes every single-power source, including a constant, for exact tracking under Eq.~\eqref{eq:source_scaling}. In the instantaneous limit $\tau_0\to0$ the lag term disappears and a single power suffices when $\mu_c=0$.

\begin{figure*}[t]
\centering\includegraphics[width=0.94\textwidth]{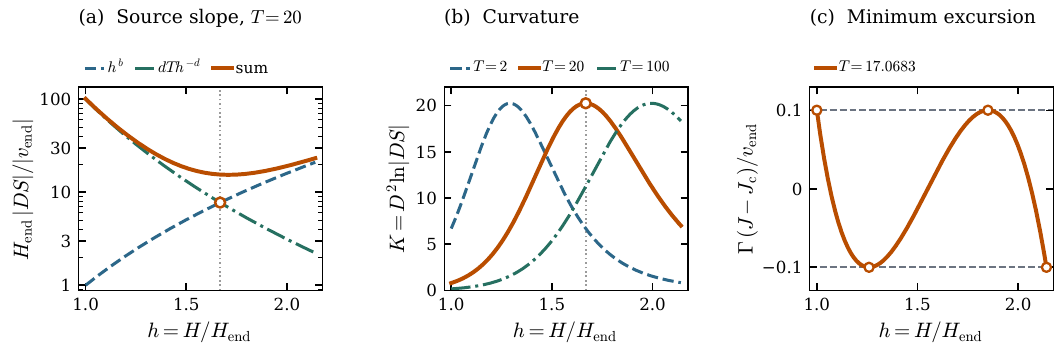}
\caption{Reconstructed drive for $m=6$, $p=\ell=2$ and $0\leq N\leq55$. Here $h=H/H_{\rm end}$ increases towards earlier times, $S=\chi J$, $D=\mathrm d/\mathrm d\ln h$, $v_{\rm end}=\dot\mu_{\rm end}$ and $T=H_{\rm end}\tau_{\rm end}$. (a) For $T=20$ the circle marks equal excursion and lag contributions to $H_{\rm end}|DS|/|v_{\rm end}|$ at $h=1.6681$. The solid curve gives their sum. (b) The same $h$ marks the peak $K=20.25$ in the logarithmic curvature, 7.37 e-folds before the end. (c) The minimum peak-to-peak variation occurs at $T=17.0683$. Subtracting the midrange $J_c$ gives alternating extrema at $\pm0.10047$ in the plotted units.}\label{fig:source}
\end{figure*}

\subsection{The relaxation crossover and four-point reconstruction}
Let $D=\mathrm d/\mathrm d\ln h$. Differentiating $S$ eliminates the unknown field offset. The two resulting terms have the same sign,
\begin{equation}
 DS=-\frac{v_0}{\epsilon_0 H_0}
       \left(h^b+d\epsilon_0 H_0\tau_0 h^{-d}\right).
 \label{eq:source_slope}
\end{equation}
Their ratio and the logarithmic curvature of this slope are
\begin{align}
 R&=\frac{h^{b+d}}{d\epsilon_0 H_0\tau_0}
     =\frac{1}{d\,\epsilon_H H\tau},\nonumber\\
 K&\equiv D^2\ln\!\left(\frac{|DS|}{S_{\rm ref}}\right)
      =(b+d)^2\frac{R}{(1+R)^2}, \label{eq:source_curvature}
\end{align}
where $S_{\rm ref}>0$ is any constant with the units of $S$. The curvature is positive. If the interval contains $R=1$, its maximum is $(1+\ell+m)^2/4$ and occurs when $d\tau=H/|\dot H|$. Thus the crossover compares the relaxation time with the time for a fractional change of $H$. In Fig.~\ref{fig:source}(a), $|DS|$ in the plotted units is $h^4+100h^{-5}$. The two terms cross at $h=100^{1/9}$, whereas their sum has its minimum at $125^{1/9}\simeq1.7100$. Panel (b) shows that the curvature peaks at the crossing. Raising $T$ from 2 to 100 moves the peak to larger $h$ at fixed height.

A microscopic calculation can also sample $S=\chi J$ directly. Take four values $h_j=h_a e^{j\delta}$, $j=0,\ldots,3$, with $\delta>0$, and form the three increments $w_j=S(h_{j+1})-S(h_j)$. With $X=e^{b\delta}$ and $Y=e^{-d\delta}$ they have the form $w_j=U X^j+V Y^j$. Equation~\eqref{eq:inverse_source} gives $UV>0$, hence $w_0w_2-w_1^2=UV(X-Y)^2>0$. The two-mode recurrence used in Prony reconstruction \cite{PottsTasche2013} reads $w_2=(X+Y)w_1-XYw_0$. Tracking fixes the product $P=XY=e^{(1-\ell)\delta}$ independently of $m$. For a known relaxation exponent $\ell$, the three increments give
\begin{equation}
 m=\frac{2}{\delta}\operatorname{arcosh}\!\left(
        \frac{w_2+P w_0}{2\sqrt{P}\,w_1}\right)-1-\ell .
 \label{eq:source_inversion}
\end{equation}
The ratio removes the source normalization and the increments remove the offset. Physical data require increments of the same sign, $w_0w_2>w_1^2$ and a positive inferred index. If the four samples determine $m$, a fifth measurement tests the prediction $w_3=(X+Y)w_2-Pw_1$. Alternatively, a value of $m$ measured from the velocity predicts the recurrence on the original four samples. For this fixed trial index, errors bounded by $\sigma$ in each $S$ give
\[
 |w_2-(X+Y)w_1+P w_0|\leq 2(1+X)(1+Y)\sigma .
\]
The coefficient is the sum of the absolute weights of the four measurements. The crossover is a useful sampling region because both contributions to the slope are appreciable there.

\subsection{A minimum source excursion over a finite interval}
For the constant mobility $\Gamma=\chi/\tau$ in Eq.~\eqref{eq:vanhove}, $p=\ell$. Choose $H_0$ at the lower end of the sampled range and take $h_j=e^{j\delta}$. In $J(h_j)$ the offset, excursion and lag scale as $x^j$, $y^j$ and $z^j$, where
\begin{equation}
 x=e^{p\delta},\qquad y=e^{(p+b)\delta},\qquad
 z=e^{-m\delta/2}.
\end{equation}
The coefficient of $z^j$ is $v_0/\Gamma$. If $E$ advances the sample index by one, $(E-1)(E-x)(E-y)$ kills any comparison constant $J_c$ and the first two modes of $J$. Applied at $j=0$, it gives $(v_0/\Gamma)(z-1)(z-x)(z-y)$. The absolute coefficients of this four-point combination sum to $2(1+x)(1+y)$, which yields
\begin{equation}
 \max_{0\le j\le3}|J(h_j)-J_c|\ \geq\ 
 \frac{|v_0|}{\Gamma}
 \frac{(1-z)(x-z)(y-z)}{2(1+x)(1+y)} .
 \label{eq:source_excursion}
\end{equation}
This inequality holds for every $\mu_c$ and $J_c$. Taking $J_c$ halfway between the largest and smallest sampled values makes twice the right-hand side a lower bound on the peak-to-peak excursion.

The coefficient in Eq.~\eqref{eq:source_excursion} is sharp on these four nodes when the relaxation amplitude and field offset are free. To see this, let $L_q$ denote the Lagrange cardinal polynomial for the node $q$ in $\{-1,1,x,y\}$. Interpolation gives $z^j=\sum_q L_q(z)q^j$ for $j=0,\ldots,3$. In units of $v_0/\Gamma$, the $y^j$ coefficient of $J$ is $-1/(b\epsilon_0H_0\tau_0)$. Since $-1<z<1<x<y$, $L_y(z)>0$, so a positive $\tau_0$ can set this coefficient to $-L_y(z)$. Choosing the offset to cancel the $x^j$ term and the comparison constant to cancel $L_1(z)$ leaves $L_{-1}(z)(-1)^j$. The amplitude of this alternating residual is exactly the dimensionless factor in Eq.~\eqref{eq:source_excursion}.

\subsection{Sharp excursion over the last 55 e-folds}
Consider $m=6$, $p=\ell=2$, and take $H_0=H_{\rm end}$. Equation~\eqref{eq:epsN} gives the range $1\leq h\leq h_*=441^{1/8}$. Four equally spaced samples in $\ln h$ give a peak-to-peak lower bound of $0.1762\,|\dot\mu_{\rm end}|/\Gamma$. The continuously sampled history gives a stronger result. In signed end-point lag units the required source is
\begin{equation}
 f(h)\equiv\frac{\Gamma J(h)}{v_0}
 =h^{-3}+a_2 h^2-c_6 h^6 ,
 \label{eq:source_benchmark}
\end{equation}
where $a_2=\mu_c/(\tau_{\rm end}v_0)$ is free and $c_6=1/(4H_{\rm end}\tau_{\rm end})>0$. Minimizing the range of $f$ is equivalent to minimizing twice the largest $|f-C|$ over $a_2,c_6$ and the comparison constant $C$.

We seek a residual $f-C$ with alternating values $+e,-e,+e,-e$ at the two endpoints and two interior stationary points \cite{Rice1960}. Solving $f(1)=f(h_2)$, $f(h_1)=f(h_*)$ and $f'(h_1)=f'(h_2)=0$ gives
\begin{align}
 (a_2,c_6)&\simeq(0.58394557,\,0.01464705),\nonumber\\
 (h_1,h_2)&\simeq(1.25942925,\,1.85002212).
 \label{eq:source_alternation}
\end{align}
For these positive coefficients, $h^4 f'=-3+2a_2h^5-6c_6h^9$ first increases and then decreases for $h>0$. The two roots exhaust the interior extrema. Any curve with smaller maximum error would differ from this residual by a linear combination of $1,h^2,h^6$ with three sign changes. The derivative of such a combination has at most one positive zero unless the combination is constant. The four alternating extrema therefore fix the optimum.

Writing $\Delta J=\max J-\min J$ over the full interval, the sharp minimum in units of the end-point lag is
\begin{equation}
 \min_{\mu_c\in\mathbb R,\,\tau_{\rm end}>0}
 \frac{\Gamma\,\Delta J}{|\dot\mu_{\rm end}|}
 =2e\simeq 0.20093137120 .
 \label{eq:continuous_excursion}
\end{equation}
The normalization uses the mobility of each history, $\Gamma=\chi_{\rm end}/\tau_{\rm end}$. At the minimum $T=H_{\rm end}\tau_{\rm end}\simeq17.0683$ and the midrange is $C\simeq1.468833$. Figure~\ref{fig:source}(c) shows the alternating residual after subtracting $J_c=C v_0/\Gamma$. To check the bound, we chose four rational nodes just inside or at the endpoints and near the two interior extrema. Weights annihilating $1,h^2,h^6$ give a lower bound. Evaluating a rational trial curve on intervals bracketing its extrema gives an upper bound. These checks yield $0.20093137120117<2e<0.20093137120130$.

We integrated the mean equation in cosmic time with $T=20$, $\mu_c=0.3\,|v_0|/H_{\rm end}$ and initial data from Eq.~\eqref{eq:inverse_source}. At 601 equally spaced times, $|\dot\mu^2h^m/v_0^2-1|$ stayed below $3\times10^{-11}$ for both rolling directions. The variance has a different history. For the minimizing $T$, constant $T_*$ and equilibrium initial variance at $N=55$, the variance equation after Eq.~\eqref{eq:decomp} gives $C_X(t_{\rm end})/(T_*\chi_{\rm end})=0.44263$. The equilibrium variance grows faster than the fluctuations can follow.

\begin{figure*}[t]
\centering\includegraphics[width=0.98\textwidth]{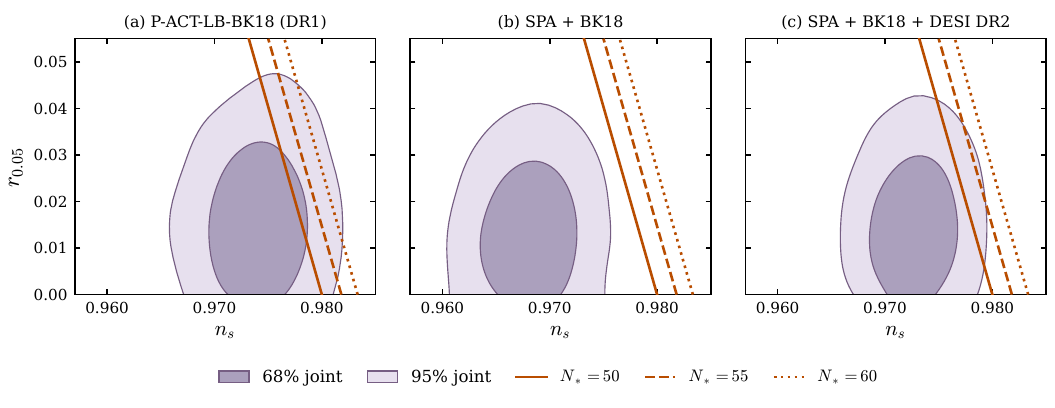}
\caption{First-order canonical predictions at $k_*=0.05\,{\rm Mpc}^{-1}$. Solid, dashed and dotted lines give Eq.~\eqref{eq:consistency} for $N_*=50$, 55 and 60, respectively. Increasing $m$ at fixed $N_*$ moves a point down and to the right. Dark and light shading enclose the joint 68\% and 95\% credible regions. (a) P-ACT-LB-BK18 with DESI DR1 \cite{Calabrese2025}. (b) SPT, Planck, ACT and BK18. (c) The same combination as in (b) with DESI DR2 BAO \cite{Balkenhol2025}. Table~\ref{tab:intersections} gives the intersecting segments.}\label{fig:nsr}
\end{figure*}

\section{Observational window}\label{sec:obs}
For the single canonical scalar of Eq.~\eqref{eq:fried} with $c_s=1$ the curvature perturbation has the standard quadratic action $S^{(2)}=M_{\rm Pl}^2\int\mathrm{d}t\,\mathrm{d}^3x\,a^3\epsilon_H[\dot{\mathcal R}^2-(\nabla\mathcal R)^2/a^2]$, free of ghost and gradient instabilities for $\epsilon_H>0$ \cite{Bardeen1980,Mukhanov1988,Sasaki1986,StewartLyth1993,Maldacena2003,Weinberg2005}. With $\epsilon_2=\mathrm{d}\ln\epsilon_H/\mathrm{d}N_a=(m+2)\epsilon_H$, first-order slow roll gives
\begin{equation}\label{eq:nsrN}
n_s\simeq1-\frac{m+4}{1+(m+2)N},\qquad r\simeq\frac{16}{1+(m+2)N}.
\end{equation}
Eliminating $m$ at fixed pivot e-fold number $N=N_*$,
\begin{equation}\label{eq:consistency}
1-n_s\simeq\frac1N+\left(2-\frac1N\right)\frac{r}{16}.
\end{equation}
Eliminating $N$ instead gives $1-n_s\simeq(m+4)r/16$, as in Eq.~(83) of the preprint \cite{Oikonomou2026b}. At fixed $N$, the first-order track approaches $n_s=1-1/N$ from below as $m\to\infty$. The term $-r/(16N)$ in Eq.~\eqref{eq:consistency} follows from using the exact end condition in the background. It is of the same slow-roll order as spectral terms omitted from Eq.~\eqref{eq:nsrN} on the observational tracks. For $m>-2$, all flow parameters from $\epsilon_2$ onward equal $(m+2)\epsilon_H<1/N$. The additional condition $\epsilon_H\ll1$ fails as $m\to-2^+$ at fixed $N$. For instance, $m=-1.999$ and $N=55$ give $\epsilon_H=0.948$.

At horizon crossing $k=aH$ one has $\mathrm{d}\ln k/\mathrm{d}N=-(1-\epsilon_H)$, since $N$ counts the e-folds remaining. The leading nonzero running is
\begin{equation}\label{eq:running}
\alpha_s\simeq-(m+2)(m+4)\epsilon_H^2,
\end{equation}
which gives $-4.11\times10^{-4}$ at $m=6$, $N=55$. The sign differs from Eq.~(87) in the preprint \cite{Oikonomou2026b}. Here $\mathrm dn_s/\mathrm dN>0$ and $\mathrm d\ln k/\mathrm dN<0$, so shorter wavelengths have a redder spectrum.

To assess the accuracy of Eq.~\eqref{eq:nsrN}, we evolved the canonical scalar and tensor modes on the exact background. Their effective potentials are $z''/z$ and $a''/a$, with $z=aM_{\rm Pl}\sqrt{2\epsilon_H}$ and primes denoting conformal-time derivatives. With $x=\ln(a/a_k)$ measured from the horizon exit of each mode $k$, $\mathrm d\epsilon_2/\mathrm dx=\epsilon_2^2$ gives
\[
 \frac{z''}{z(aH)^2}=2-\epsilon_H+
 \frac{3-\epsilon_H}{2}\epsilon_2+\frac34\epsilon_2^2 .
\]
We imposed positive-frequency data $u_k=1/\sqrt{2k}$, $u_k'=-ik u_k$ up to an overall phase at $k/(aH)=350$ and evaluated both spectra at $x=10$ for each mode. We estimated $n_s-1$ from the difference in $\ln\mathcal P_{\mathcal R}$ divided by the difference in $\ln k$ for modes exiting at $N_*\pm0.02$. Repeating the calculation with initial ratios 700 and 1400 changed $n_s$ by less than $3\times10^{-7}$ and $r$ by less than $2\times10^{-8}$.

At $m=6$ and $N_*=55$, mode evolution gives $(n_s,r)=(0.97750,0.03580)$ compared with $(0.97732,0.03628)$ at first order. The two values of $r$ straddle the marginal BK18 limit $r_{0.05}<0.036$ \cite{BK2021}. Both points lie within $5\times10^{-5}$ in $n_s$ of the linearly interpolated 95\% boundary in Fig.~\ref{fig:nsr}(c) at their respective $r$. The slow-roll correction therefore matters when assessing a point this close to the contour.

\begin{table}[t]
\caption{Intervals in $r_{0.05}$ where the first-order tracks cross the joint contours of Fig.~\ref{fig:nsr}. A dash denotes no intersection. The open lower end for $N_*=50$ corresponds to $m\to\infty$.}\label{tab:intersections}
\centering
{\small
\setlength{\tabcolsep}{3.2pt}
\begin{tabular}{@{}lccc@{}}
\toprule
Panel and region & $N_*=50$ & $N_*=55$ & $N_*=60$\\
\midrule
(a) 68\% & $0.012$--$0.031$ & --- & ---\\
(a) 95\% & $(0,0.047]$ & $0.003$--$0.047$ & $0.011$--$0.045$\\
(b) 68\%, 95\% & --- & --- & ---\\
(c) 68\% & --- & --- & ---\\
(c) 95\% & $0.006$--$0.042$ & $0.020$--$0.036$ & ---\\
\bottomrule
\end{tabular}\par}
\end{table}

For orientation, the Planck 2018 central value $n_s=0.9649$ \cite{PlanckInflation2020} would require $r\simeq0.137$ on the $N_*=55$ line. Planck and ACT with CMB lensing and DESI DR1 baryon acoustic oscillations (BAO) give $n_s=0.9743\pm0.0034$ in the base cosmology \cite{ACTDR6Louis2025}. When $r$ is allowed to vary, the joint contours retain the covariance between the two observables. We intersected the lines in Fig.~\ref{fig:nsr} with the vector boundary in Fig.~10 of Ref.~\cite{Calabrese2025} and the \href{https://github.com/Lbalkenhol/r_ns_2025/tree/87df371ed685988c596d0442167277545927eab9/contour_lines}{released contour coordinates} of Ref.~\cite{Balkenhol2025}. Table~\ref{tab:intersections} lists the resulting segments. Their endpoints can extend beyond a one-dimensional marginal limit, such as $r_{0.05}<0.038$ for panel (a) \cite{Calabrese2025}.

In Fig.~\ref{fig:nsr}(a) only the $N_*=50$ line intersects the 68\% region. The ACT analysis also gives a separate comparison with DESI DR2 in its Fig.~59 \cite{Calabrese2025}. There the 55-e-fold line crosses the 68\% region at $r\simeq0.018$--$0.027$.

Panels (b) and (c) isolate the effect of adding DESI DR2 BAO to SPT, Planck, ACT (SPA) and BK18 \cite{Balkenhol2025}. Without BAO all three lines pass to the right of the 95\% contour. With BAO the 50- and 55-e-fold lines intersect that region. At $N_*=55$ the lower intersection is near $0.020$ in panel (c) and $0.003$ in panel (a). These two panels differ in both their CMB data and their BAO release. Their separation illustrates the range in $r$ of interest for future $B$-mode measurements \cite{SimonsObservatory2019,LiteBIRD2023}.

Applying these constraints to a microscopic model requires the exponent of the canonically normalized mean. For example, if the mean shares the value $m_{\rm fixed}=0$ in Eq.~\eqref{eq:modelA}, then $n_s\simeq0.964$ and $r\simeq0.144$ at $N_*=55$, above the plotted range. For $-2<m<0$, the predicted $r$ increases further wherever slow roll holds.

\section{Conclusions}\label{sec:conclusions}
A canonical tracking trajectory fixes the source history of a linearly relaxing condensate up to an offset and the rolling direction once the response coefficients and the field normalization are specified. The excursion and the lag enter $\chi J$ with opposite signs. Their derivatives with respect to $\ln H$ add, and the curvature of the logarithm of the absolute slope peaks when $(\ell+m/2)\tau=H/|\dot H|$. A microscopic calculation can check this prediction by measuring $\chi J$ at successive values of $H$.

The distinction between the motion of the mean and the response of the state is measurable. Squeezing a centred oscillator changes its quantum state while leaving the mean at rest. In a noisy relaxational mode, changing the sampling interval changes the measured fluctuation velocity. For the mean itself, Eq.~\eqref{eq:continuous_excursion} gives a sharp constraint on the drive. With constant mobility, $m=6$ and $p=\ell=2$, even the optimal choice of offset and relaxation time requires a variation of $0.20093\,|\dot\mu_{\rm end}|/\Gamma$ over 55 e-folds.

The Hamiltonian in Eq.~\eqref{eq:osc} describes a collective coordinate coupled to a source. The relaxation law in Eq.~\eqref{eq:OU} is a separate dynamical assumption. For another theory of gravity one first needs a monotonic background solution of the coupled scalar and metric equations, including the gravitational constraints. If the same mean equation and constant field map hold, one can reconstruct the drive along that solution from
\begin{equation}\label{eq:general}
 \mu(H)=\mu(H_0)+\int_{H_0}^{H}
 \frac{\dot\mu(\bar H)}{\dot H(\bar H)}\,\mathrm d\bar H,
 \qquad J=\frac{\mu+\tau\dot\mu}{\chi}.
\end{equation}
The lag $\tau\dot\mu$ depends on the instantaneous tracking velocity. The integral depends on how quickly the background evolves. For $-\dot H\propto H^{-\nu}$, the excursion power becomes $b_\nu=1+\nu-m/2$. The integral is logarithmic at $b_\nu=0$, and the two powers coincide at $b_\nu=-d$. In the power-law $k$-essence example of Ref.~\cite{OikonomouKessence2026}, a kinetic term proportional to $(\dot\phi^2/2)^q$ with $q>1/2$ on the decreasing-$H$ branch gives $\nu=mq$ and $c_s^2=1/(2q-1)$. The product of the two geometric ratios is then $\exp\{[1-\ell+m(q-1)]\delta\}$. Its dependence on $m$ for $q\ne1$ changes the inversion in Eq.~\eqref{eq:source_inversion}.

For the scalar--Gauss--Bonnet interaction $-f(\phi)\mathcal G/2$ considered in Refs.~\cite{Oikonomou2021EGB,Oikonomou2024EGB}, with $\mathcal G$ the Gauss--Bonnet invariant, the background equation is
\begin{equation}\label{eq:egb}
 -2(M_{\rm Pl}^2-4H\dot f)\dot H
 =\dot\phi^2-4H^2(\ddot f-H\dot f).
\end{equation}
Imposing luminal tensor propagation during inflation sets $\ddot f=H\dot f$ for a regular tensor kinetic term \cite{Oikonomou2021EGB}. The factor $M_{\rm Pl}^2-4H\dot f$ remains. The near-luminal treatment of Ref.~\cite{Oikonomou2024EGB} also allows a small nonzero difference. Both analyses recover the canonical rate at leading order under their respective small-coupling assumptions. Retaining the coupling requires evaluating Eq.~\eqref{eq:general} on the resulting background and recalculating the excursion bound and perturbation spectra for that model.

For the canonical scalar, the end condition fixes a family of first-order lines in the $(n_s,r)$ plane. The location of the observable pivot on these lines depends on reheating. At $N_*=55$, the 95\% contour in Fig.~\ref{fig:nsr}(c) intersects the line over $r\simeq0.020$--$0.036$. The $m=6$ example lies near its upper end, where direct mode evolution resolves a shift in $r$ of about $-4.8\times10^{-4}$.

\begin{acknowledgments}
A. \"O. acknowledges networking support from COST Actions CA21106 (CosmicWISPers), CA22113 (THEORY-CHALLENGES), CA21136 (CosmoVerse), CA23130 (BridgeQG), CA23115 (RQI), CA24139 (SCALES), CA24153 (EPIGRAPHY), CA24101 (FuSe),  CA25172  (AIFORIA), and CA24149 (EXPAND) funded by COST (European Cooperation in Science and Technology).  A. \"O. thanks Eastern Mediterranean University, TUBITAK, and ULAKBIM.
\end{acknowledgments}

\clearpage
\bibliography{references}
\end{document}